\documentclass[aps,superscriptaddress,nofootinbib]{revtex4-2}
\usepackage[colorlinks=true, pdfstartview=FitV, linkcolor=blue, citecolor=red, urlcolor=magenta]{hyperref}
\usepackage{graphicx}
\usepackage{latexsym}
\usepackage{amsmath}
\usepackage{amsfonts}
\usepackage{amssymb}
\usepackage{verbatim}
\usepackage{braket}
\usepackage{orcidlink}
\usepackage{ulem}

\newcommand{\be}{\begin{equation}}
\newcommand{\ee}{\end{equation}}
\newcommand{\bea}{\begin{eqnarray}}
\newcommand{\eea}{\end{eqnarray}}

\newcommand{\ben}{\begin{eqnarray}}
\newcommand{\een}{\end{eqnarray}}

\begin{document}

\title{Casimir effect for a charged massive scalar field in a magnetic background with Lorentz-violating aether in a compact extra dimension}

\author{R. A. Dantas\,\orcidlink{0009-0006-6043-3491}}
\email{robsonalvesdantas@gmail.com}
\affiliation{Departamento de F\'{\i}sica, Universidade Federal de Campina Grande,\\
Caixa Postal 10071, 58429-900, Campina Grande, Para\'{\i}ba, Brazil.}

\author{S. W. R. da Silva}
\email{steniowoney@gmail.com}
\affiliation{Departamento de F\'{\i}sica, Universidade Federal de Campina Grande,\\
Caixa Postal 10071, 58429-900, Campina Grande, Para\'{\i}ba, Brazil.}

\author{M. B. Cruz\,\orcidlink{0000-0002-6270-6207}}
\email{messiasdebritocruz@servidor.uepb.edu.br}
\affiliation{Centro de Ciências Exatas e Sociais Aplicadas (CCEA), Universidade Estadual da Paraíba (UEPB), R. Alfredo Lustosa Cabral, s/n, Salgadinho, Patos - PB, 58706-550 - Brazil.}

\author{K. E. L. de Farias\,\orcidlink{0000-0002-9418-9566}}
\email{klecio.lima@uaf.ufcg.edu.br}
\affiliation{Departamento de F\'{\i}sica, Universidade Federal de Campina Grande,\\
Caixa Postal 10071, 58429-900, Campina Grande, Para\'{\i}ba, Brazil.}
\affiliation{Centre of Excellence ENSEMBLE3 Sp. z o. o., Wolczynska Str. 133, 01-919, Warsaw, Poland}

\author{E. Passos\,\orcidlink{0000-0003-1718-6385}}
\email{passos@df.ufcg.edu.br}
\affiliation{Departamento de F\'{\i}sica, Universidade Federal de Campina Grande,\\
Caixa Postal 10071, 58429-900, Campina Grande, Para\'{\i}ba, Brazil.}
\affiliation{Unidade Acad\^emica de Matem\'atica, Universidade Federal de Campina Grande,\\ 58429-970,  Campina Grande, Para\'{\i}ba, Brazil.}

\author{F. A. Brito\,\orcidlink{0000-0003-1718-6385}}
\email{passos@df.ufcg.edu.br}
\affiliation{Departamento de F\'{\i}sica, Universidade Federal de Campina Grande,\\
Caixa Postal 10071, 58429-900, Campina Grande, Para\'{\i}ba, Brazil.}
\affiliation{Unidade Acad\^emica de Matem\'atica, Universidade Federal de Campina Grande,\\ 58429-970,  Campina Grande, Para\'{\i}ba, Brazil.}


\begin{abstract}
We investigate the Casimir effect produced by a charged massive scalar field confined between two parallel plates in the presence of a uniform magnetic field and a Lorentz-violating aether background in a compact extra dimension. The field satisfies Neumann boundary conditions on the plates and quasiperiodic conditions along the fifth dimension. Using canonical quantization and the Abel–Plana summation formula, we derive an analytical expression for the renormalized vacuum energy, the corresponding Casimir interaction energy and the Casimir force. Our numerical results show that the force remains attractive and exhibits a symmetric dependence on the quasiperiodicity parameter around $\beta=0.5$, where its magnitude is minimized. Increasing the field mass, magnetic field strength, or Lorentz-violating parameter suppresses the attractive interaction, whereas increasing the compactification length enhances it. In the weak magnetic field regime, the leading magnetic correction is quadratic in the field strength, whereas the strong magnetic field regime exhibits an exponential suppression of the interaction Casimir energy. These results demonstrate how magnetic fields and aether-induced Lorentz violation jointly modify the Casimir effect in compact extra dimensions.
\end{abstract}
 \maketitle


\section{Introduction}

The Casimir effect constitutes one of the most significant macroscopic manifestations of the quantum vacuum. First predicted theoretically by H. B. Casimir in 1948 \cite{Casimir_48}, this phenomenon was experimentally confirmed with high precision in the late 1990s \cite{Lamoreaux_97,Mohideen_98}, establishing itself as an important effect in quantum field theory and a valuable probe of quantum vacuum properties. In his seminal work, Casimir showed that quantum vacuum fluctuations of the electromagnetic field give rise to an attractive force between two neutral, perfectly conducting, parallel plates separated by a distance $a$. The Casimir force per unit area is proportional to $a^{-4}$.

The Casimir force is sensitive to external conditions. In particular, the presence of an external magnetic field modifies the Casimir interaction between two parallel plates, leading to a suppression of the force in the bosonic case and an enhancement in the fermionic case \cite{Cougo_99,Cougo_01,Ostrowski_06,Sitenko_14}. The combined effects of magnetic fields and finite temperature on the Casimir interaction have also been investigated in Refs. \cite{Erdas_11,Erdas_13,Erdas_14,Erdas_16}.

Despite the remarkable success of special relativity, Lorentz invariance has been extensively tested over the past decades. In 1989, V. A. Kostelecký and S. Samuel identified a mechanism within string theory that allows for spontaneous Lorentz-symmetry violation at the Planck energy scale \cite{Kostelecký_89}. This violation arises from tensor fields acquiring nonvanishing vacuum expectation values, thereby inducing preferred directions and anisotropies in spacetime. Since then, a substantial body of work has examined the impact of different types of Lorentz violation on the Casimir effect \cite{Frank_06,Martin-Ruiz_16,Martin-Ruiz_17,Morales_15,Silva_19,Maluf_20,Escobar_20.1,Escobar_20.2,Cruz_20,Farias_22,Dantas_23,Erdas_25.1,Erdas_25.3}, including studies that incorporate external magnetic fields \cite{Erdas_23,Erdas_24,Erdas_25.2}.

The first attempts to unify gravity and electromagnetism originated in Kaluza–Klein theory \cite{Kaluza_21,Klein_26}, which extends spacetime to a five-dimensional manifold. With the advent of string theory, models involving extra spatial dimensions gained broader acceptance. In this context, Carroll and Tam proposed, in 2008, the existence of Lorentz-violating tensor fields, called “ether” fields, with nonzero vacuum expectation values in an extra dimension compactified on a circle of radius $R$ \cite{Carrol_08}. They demonstrated that interactions with such ether fields modify the dispersion relations of quantum fields. As a consequence, Cruz et al. investigated, in $\mathbf{M}_{4}$, the resulting modifications to the Casimir energy between two parallel plates due to Lorentz-violating aether for a massive scalar field \cite{Cruz_17} and its thermal corrections \cite{Cruz_18}, as well as for a massive fermionic field \cite{Cruz_19}. Complementing these studies, A. Erdas analyzed the Casimir effect for massive scalar fields with this Lorentz-symmetry breaking in the presence of an external magnetic field \cite{Erdas_20}. More recently, Ref. \cite{Farias_24} investigated the impact of a Lorentz-violating aether field in a compact extra dimension within the Kaluza–Klein framework on the Casimir effect. It was shown that the electromagnetic Casimir force between the plates depends explicitly on the size of the fifth dimension and on the aether coupling parameter. Following this work, \cite{Rohim_25} evaluated the same problem for a massive fermionic field, with an extension to magnetic corrections subsequently provided in \cite{Erdas_26}. Finally, there is the work \cite{Farias_26} that evaluated this problem for a massive scalar field, which we intend to extend in this work by including a magnetic field. 

The present work is organized as follows: Section~\ref{model_theory} introduces the theoretical model, where a charged massive complex scalar field is coupled to a Lorentz-violating aether background in a five-dimensional spacetime $M^4\times S^1$ and to a uniform external magnetic field, leading to a modified dispersion relation with Landau quantization. In Section~\ref{casimir_effect}, we establish the Neumann boundary conditions on the plates and the quasiperiodicity conditions along the compact extra dimension, perform the canonical quantization of the field, and derive the renormalized vacuum energy by means of the Abel--Plana summation formula. We then decompose it into surface, bulk and interaction contributions, obtain the Casimir force, and numerically analyze how the quasiperiodicity parameter, the compactification length, the aether coupling and the magnetic field affect the interaction. Section~\ref{limits} is dedicated to the weak and strong magnetic field limits, in which we obtain the leading magnetic corrections to the Casimir force and its exponential suppression, respectively. Finally, Section~\ref{conclusion} presents our concluding remarks. Throughout this article, we adopt natural units $\hbar = c = 1$ and the metric signature $(+,-,-,-,-)$.

\section{Five-dimensional Lorentz-violating model in a magnetic background}
\label{model_theory}

In this section, we introduce the theoretical model to be investigated in the present work. This model was proposed in \cite{Farias_26}, and is described by a complex massive scalar field $\phi(x_a)$ defined in a five-dimensional flat spacetime $\mathbf{M}^{4}\times \mathbf{S}^{1}$ with coordinates $x_{a} = \{ x_{\mu}, x_{5} \}$. Here, the extra spatial dimension $x_{5}$ is compactified on a circle of length $b$, and Lorentz-symmetry violation is introduced through the coupling of the scalar field with a constant five-vector background aether $u^{a}$.

Furthermore, the interaction with the electromagnetic field is implemented through the five-dimensional covariant derivative $D_{a}=\partial_{a}+i e A_{a}$, where the gauge potential satisfies $A_{a} = ( A_{\mu }, 0 )$, i.e., it has nonvanishing components only in the four-dimensional sector. Under these assumptions, the dynamics of the scalar field is described by the following Lagrangian density:
\begin{eqnarray} \label{lagrangian_density}
    \mathcal{L} = \left(D_{a} \phi\right)^{*}\left(D^{a} \phi\right)-m^{2} \phi^{*} \phi-\frac{1}{\mu_{\phi }^{2}} u^{a} u^{b}\left(D_{a} \phi\right)^{*}\left(D_{b} \phi\right) \ ,
\end{eqnarray}
where $m$ is the mass of the scalar field and $\mu_{\phi}$ is a coupling parameter with mass dimension that characterizes the scale of the Lorentz-symmetry violation.

Following the standard methodology, the equation of motion for the complex scalar field is obtained by using the Euler–Lagrange equation:
\begin{equation} \label{euler_lagrange_eq}
    \frac{\partial \mathcal{L}}{\partial \phi^{*}}-\partial_{a}\left(\frac{\partial \mathcal{L}}{\partial\left(\partial_{a} \phi^{*}\right)}\right)=0 \ .
\end{equation}
Thus, substituting Eq. \eqref{lagrangian_density} into the expression above, we obtain the following modified Klein–Gordon equation:
\begin{equation} \label{modified_llein–gordon}
    \left(D_{a} D^{a}+m^{2}-\frac{1}{\mu_{\phi}^{2}} u^{a} u^{b} D_{a} D_{b}\right) \phi=0 \ .
\end{equation}
At this point, it is important to note that the additional term proportional to $u^{a} u^{b}$ introduces an anisotropic correction to the kinetic operator, reflecting the existence of a preferred direction in the higher-dimensional spacetime. Furthermore, the energy-momentum tensor for the complex scalar field $\phi$ is defined as:
\begin{equation} \label{energy_tensor}
    T_{ab} = \frac{\partial \mathcal{L}}{\partial (\partial^{a} \phi)} \partial_{b} \phi + \frac{\partial \mathcal{L}}{\partial (\partial^{a} \phi^{*})} \partial_{b} \phi^{*} - \eta_{ab} \mathcal{L} \ .
\end{equation}
By substituting the Lagrangian density of Eq. \eqref{lagrangian_density} into this expression, we can evaluate the vacuum expectation value of the energy-momentum tensor. This step is essential for determining the Casimir energy in the presence of the Lorentz-violating background, the compactified dimension, and the external electromagnetic field.

By choosing the background vector as $u^{a}=(0,0,0,0, v)$ and defining the dimensionless parameter $\alpha_{\phi} = v/\mu_{\phi}$, we arrive at the following equation of motion:
\begin{equation}
    \Bigg[D_\mu D^\mu-(1+\alpha_\phi^2)\partial_5^2+m^2\Bigg]\phi=0 \ ,
\end{equation}

where $D_\mu=\partial_\mu+ieA_\mu$.

In order to describe the physical configuration relevant to the Casimir effect discussed in the following sections, we specify the external electromagnetic background as a uniform magnetic field perpendicular to the plates, $\mathbf{B}=B\hat{\mathbf{z}}$ (as illustrated in Fig. \ref{fig:magnetic}), which corresponds to the gauge potential $A_{\mu}=(0,-y B, 0,0)$. Thus, the modified Klein–Gordon equation becomes:

\begin{figure}[h!]
    \centering
    \includegraphics[width=0.5\linewidth]{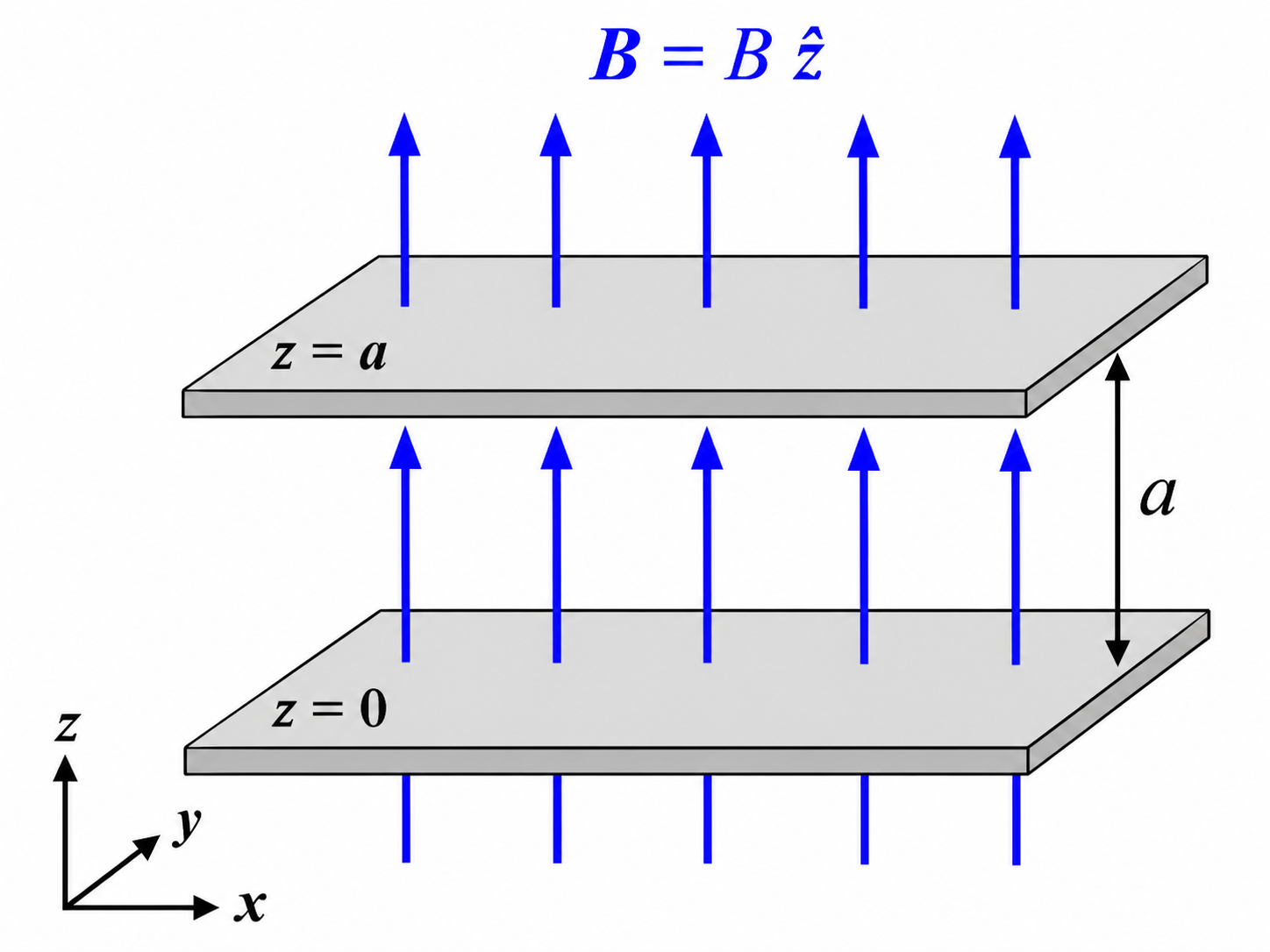}
    \caption{Two parallel plates located at $z=0$ and $z=a$, separated by a distance $a$, in the presence of a uniform external magnetic field $\mathbf{B}=B\hat{\mathbf{z}}$, perpendicular to the plates.}
    \label{fig:magnetic}
\end{figure}

\begin{equation} \label{moviment_equation}
    \Bigg[\partial_t^2-(\partial_x-ieBy)^2-\partial_y^2-\partial_z^2-(1+\alpha_\phi^2)\partial_5^2+m^2\Bigg]\phi=0 \ .
\end{equation}
Consequently, the $T^{00}$ component of the energy-momentum tensor, which represents the Hamiltonian density $\mathcal{H}$, is given by:
\begin{eqnarray} \label{densidade hamiltoniana}
    T^{0 0}=\mathcal{H}=\partial_{t} \phi^{*} \partial_{t} \phi+\left(\partial_{x}+i e B y\right) \phi^{*}\left(\partial_{x}-i e B y\right) \phi+\partial_{y} \phi^{*} \partial_{y}\phi + \partial_{z} \phi^{*} \partial_{z} \phi+m^{2} \phi^{*} \phi+\left(1+\alpha_\phi^2\right) \partial_{5} \phi^{*} \partial_{5}\phi \ .
\end{eqnarray}

Due to our choice of a uniform magnetic field and the corresponding gauge configuration, the equation of motion is translationally invariant in the $t, x, z,$ and $x_{5}$ coordinates. However, the dependence on the transverse coordinate $y$ remains nontrivial due to the magnetic interaction term. This structure allows for the separation of variables, reducing the problem to a one-dimensional differential equation in the $y$-coordinate, analogous to the Landau level problem. Therefore, we adopt the following plane-wave ansatz for the scalar field:
\begin{equation} \label{ansatz}
    \phi\left(t, x, y, z, x_{5}\right)=F(y) e^{i\left(-\omega t+k_{x}\cdot x+k_{z}\cdot z+k_{5} \cdot x_{5}\right)} \ .
\end{equation}
Substituting the Eq. \eqref{ansatz} into Eq. \eqref{moviment_equation}, we obtain a differential equation that depends only on the coordinate $y$:
\begin{equation}
    F^{\prime \prime}(y)+\left(\omega ^{2}-k_{x}^{2}-k_{z}^{2}-\left(1+\alpha_{\phi}^{2}\right) k_{5}^{2}-m^{2}+2 e B k_{x} y-e^{2} B^{2} y^{2}\right) F(y)=0 \ .
\end{equation}
Consequently, the function $F(y)$ assumes the form of an harmonic oscillator problem associated with Landau quantization, given by
\begin{equation}
    F_{n}(y)=e^{-\frac{e B}{2}\left(y-y_{0}\right)^{2}} \cdot H_{n}\left[\sqrt{e B}\left(y-y_{0}\right)\right] \ .
\end{equation}
Here, $y_{0}=k_{x}/(eB)$ and $H_{n}$ is the Hermite polynomial of degree $n$. Thus, the effect of the magnetic field is to discretize the transverse momentum contribution, replacing it with the Landau levels $2eB(n+1/2)$, where $n = 0, 1, 2, \dots$. Consequently, the dispersion relation is given by:
\begin{equation} \label{dispersion_relation}
    \omega_{n k_z k_5} = \sqrt{k_{z}^{2}+\left(1+\alpha_{\phi}^{2}\right) k_{5}^{2}+m^{2}+2 e B\left(n+\frac{1}{2}\right)} \ .
\end{equation}

\section{Vacuum Energy and Casimir Force}
\label{casimir_effect}

In the present section, we describe the physical geometry of the Casimir setup, as well as the appropriate boundary conditions for the scalar field. Finally, we calculate the vacuum energy and the Casimir force for this physical system.

\subsection{Geometry and Boundary Conditions}

\begin{figure}[!htb]
    \includegraphics[scale=0.35]{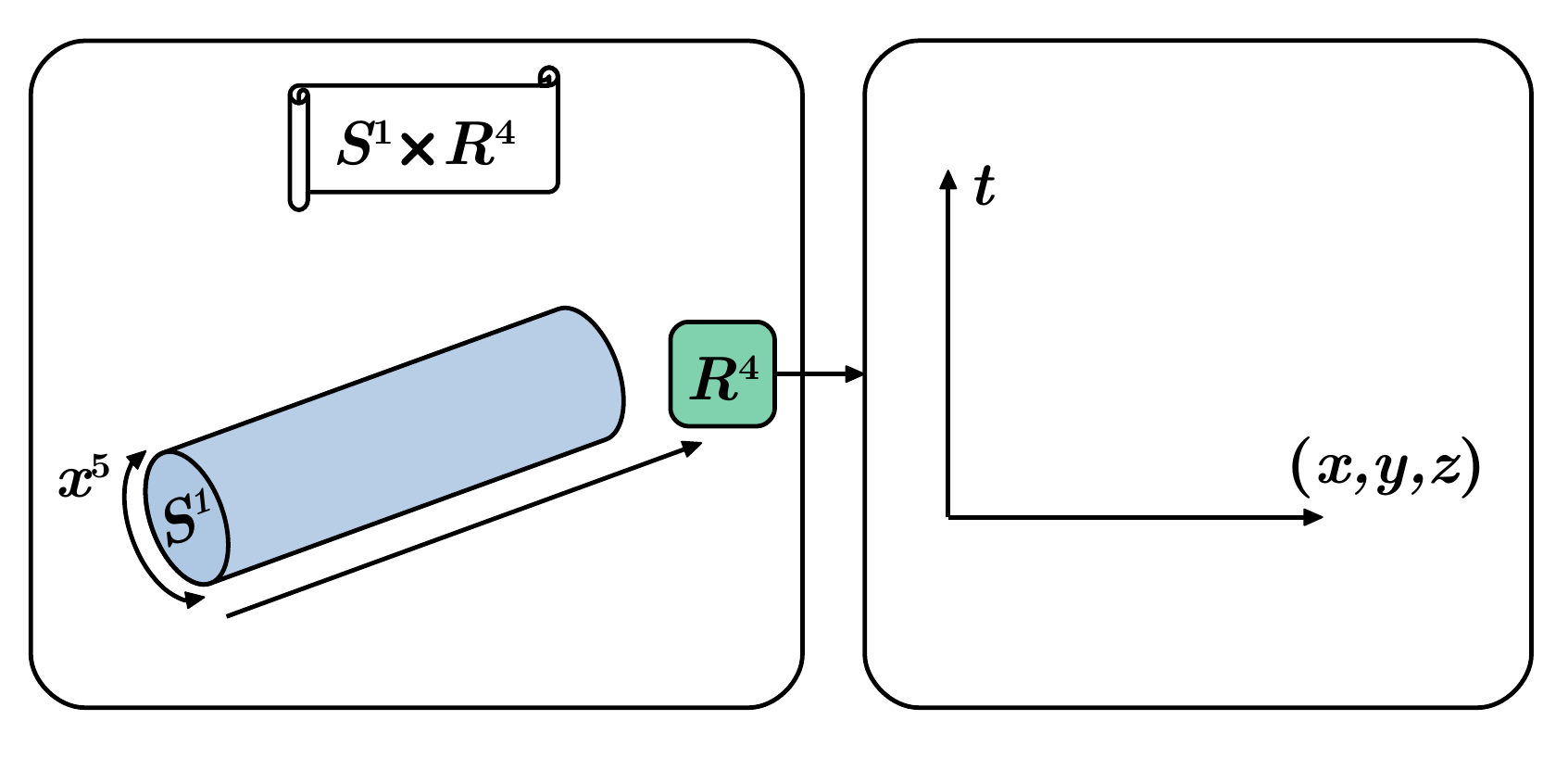}
    \caption{Schematic representation of the extra dimension $x^5$, compactified into a circle of compactification length.}
    \label{fig001}
\end{figure}

We consider the system to be confined between two large, parallel, ideal plates separated by a distance $a$ along the $z$-axis. Furthermore, the fifth spatial dimension $x_{5}$ is compactified on a circle of length $b$ (see illustration in Fig. \ref{fig001}). Thus, the scalar field must satisfy boundary conditions both in the compact extra dimension and along the direction perpendicular to the plates.

We adopt quasiperiodic boundary conditions along the compact dimension $S^{1}$, which generalize the periodic and antiperiodic cases:
\begin{equation} \label{quasiperiodic_boundary}
    \phi(x_{5}+b) = e^{2 \pi i \beta} \phi(x_{5}) \ , \quad  \text{with} \quad 0 \leqslant \beta \leqslant 1 \ .
\end{equation}
The parameter $\beta$ characterizes the phase acquired by the field after one complete translation along the compact dimension. Thus, this boundary condition interpolates between the periodic and antiperiodic cases. In particular, for $\beta = 0$, one recovers the periodic condition $\phi(x_{5}+b) = \phi(x_{5})$, while for $\beta = 1/2$, the field satisfies the antiperiodic condition $\phi(x_{5}+b) = -\phi(x_{5})$. Under this condition, the momentum components along the fifth dimension are quantized as:
\begin{equation} \label{k_5_quantized}
    k_{5} = k_{q} = \frac{2 \pi}{b}(q + \beta) \ , \quad \text{where} \quad q \in \mathbb{Z} \ .
\end{equation}

Regarding the boundaries at $z=0$ and $z=a$, we impose Neumann boundary conditions on the plates:
\begin{equation}
    \left.\partial_{z} \phi\right|_{z=0}=0 \quad,\left.\quad \partial_{z} \phi\right|_{z=a}=0 \ .
\end{equation}
Under these conditions, the momentum component along the $z$-direction is quantized as:
\begin{equation} \label{k_z_quantized}
    k_{z}=k_{l}=\frac{\pi l}{a} , \ \text{where} \ l=0,1,2,3,\ldots
\end{equation}

These boundary conditions, together with the quasiperiodicity in the extra dimension in Eq. \eqref{k_5_quantized}, lead to the discretization of the corresponding momentum components and determine the spectrum of normal modes required for the canonical quantization of the field.

\subsection{Canonical Quantization and Field Expansion}

By combining the discretization in the $z$ and $x_{5}$ directions with the Landau levels in the transverse plane, the dispersion relation assumes the form:
\begin{equation}
    \omega_{n l q}=\sqrt{\left(\frac{\pi l}{a}\right)^{2}+\left(1+\alpha_{\phi}^{2}\right)\left[\frac{2 \pi}{b}(\beta+q)\right]^{2}+m^{2} + 2e B\left(n+\frac{1}{2}\right)} \ .
\end{equation}
Consequently, the spatial eigenmodes $u_{n l k_{x} q}(\vec{r})$ are given by:
\begin{equation}
    u_{n l k_{x} q}(\vec{r})=C_{n}\cdot e^{i k_{x} \cdot x} \cdot e^{i k_{q} \cdot x_{5}} \cdot \cos\left(k_{l}\cdot z\right) \cdot e^{-\frac{e B}{2}\left(y-y_{0}\right)^{2}} \cdot H_{n}\left(\sqrt{e B}\left(y-y_{0}\right)\right) .
\end{equation}
Since we are dealing with a complex field, the canonical expansion must include both particle and antiparticle modes. The field operator is thus expressed as:
\begin{equation} \label{operador campo}
    \phi(\vec{r}, t)=\int_{-\infty}^{\infty} d k_{x} \sum_{q=-\infty}^{\infty} \sum_{l=0}^{\infty} \sum_{n=0}^{\infty}\left (a_{n l k_{x} q} u_{n l k_{x} q}(\vec{r}) e^{-i \omega_{n l q}t}+b_{n l k_{x} q}^{\dagger} u_{n l k_{x} q}^* (\vec{r}) e^{i \omega_{n l q}t}\right ) ,
\end{equation}
where $a_{n l k_{x} q}$ and $b_{n l k_{x} q}$ denote the annihilation operators for particles and antiparticles, respectively. By imposing the orthonormality condition over the quantization volume $\Gamma$:
\begin{equation}
    \int_{\Gamma} d^{4} \vec{r} u_{n_{1} l_{1} k_{1} q_{1}}(\vec{r}) \cdot u_{n_{2} l_{2} k_{2} q_{2}}^{*}(\vec{r})= \delta\left(k_{x_{1}}-k_{x_{2}}\right) \delta_{l_{1}, l_{2}} \delta_{n_{1}, n_{2}} \delta_{q_{1}, q_{2}} \ ,
\end{equation}
we determine the normalization constant $C_n$ to be:
\begin{equation}
    C_{n}=\begin{cases}
    \left(e B \right)^{1 / 4}\left(ab 2^{n+1} n!\pi^{3 / 2}\right)^{-1 / 2} & \text{for } l = 0, \\ 
    \left(e B \right)^{1 / 4}\left(ab 2^{n} n!\pi^{3 / 2}\right)^{-1 / 2} & \text{for } l \geq 1 .
    \end{cases}
\end{equation}

Finally, starting from the canonical commutation relations for the field operators and their conjugate momenta:
\begin{align}
    \left[\phi\left(\vec{r}_{1}, t\right), \partial_{t} \phi^{\dagger}\left(\vec{r}_{2}, t\right)\right] &= i \delta^{4}\left(\vec{r}_{1}-\vec{r}_{2}\right) , \\
    \left[\phi\left(\vec{r}_{1}, t\right), \phi\left(\vec{r}_{2}, t\right)\right] &= \left[\partial_{t} \phi^{\dagger}\left(\vec{r}_{1}, t\right), \partial_{t} \phi^{\dagger}\left(\vec{r}_{2}, t\right)\right] = 0 \ ,
\end{align}
and utilizing the mode completeness relation:
\begin{equation}
    \int_{-\infty}^{\infty} d k_{x} \sum_{q=-\infty}^{\infty} \sum_{l=0}^{\infty} \sum_{n=0}^{\infty} u_{n l k_{x} q}\left(\vec{r}_{1}\right) u_{n l k_{x} q}^{*}\left(\vec{r}_{2}\right) = \delta^{4}\left(\vec{r}_{1}-\vec{r}_{2}\right) \ ,
\end{equation}
we obtain the nonvanishing commutation relations for the creation and annihilation operators:
\begin{equation} \label{comutadores}
    \left[ a_{n_{1}l_{1}k_{x_{1}}q_{1}}, a^{\dagger}_{n_{2}l_{2}k_{x_{2}}q_{2}} \right] = \left[ b_{n_{1}l_{1}k_{x_{1}}q_{1}}, b^{\dagger}_{n_{2}l_{2}k_{x_{2}}q_{2}} \right] = \frac{1}{2\omega_{n_{1}l_{1}q_{1}}} \delta_{n_{1},n_{2}} \delta_{l_{1},l_{2}} \delta_{q_{1},q_{2}} \delta(k_{x_{1}}-k_{x_{2}}) \ .
\end{equation}

\subsection{Vacuum Energy}

By substituting the mode expansion given in Eq. \eqref{operador campo} into the Hamiltonian density, Eq. \eqref{densidade hamiltoniana} and, utilizing the commutation relations Eq. \eqref{comutadores}, the vacuum expectation value of the total energy takes the form:
\begin{equation}
    E_{\text{vac}} = \langle 0| H |0\rangle = \int_{\Gamma} d^{4}r \, \langle 0| \mathcal{H} |0\rangle = \frac{L^{2} e B}{2 \pi} \sum_{n=0}^{\infty} \sum_{q=-\infty}^{\infty} \sum_{l=0}^{\infty} \omega_{n l q} \ ,
\end{equation}
where $L^2$ represents the area of the parallel plates and the factor $L^{2} e B/(2 \pi)$ accounts for the degeneracy of the Landau levels in the transverse plane. Writing the dispersion relation in full, the vacuum energy is explicitly expressed as:
\begin{equation} \label{energia do vácuo}
    E_{\text{vac}} = \frac{L^{2} e B}{2 \pi} \sum_{n=0}^{\infty} \sum_{q=-\infty}^{\infty} \sum_{l=0}^{\infty} \sqrt{\left(\frac{\pi l}{a}\right)^{2}+\left(1+\alpha_{\phi}^{2}\right)\left[\frac{2 \pi}{b}(q + \beta)\right]^{2}+m^{2}+2 e B\left(n+\frac{1}{2}\right)} \ .
\end{equation}

\subsection{Renormalized vacuum energy}

The equation \eqref{energia do vácuo} is formally divergent and requires a regularization and a renormalization procedure. Note that since we are dealing with three infinite summations, the physical Casimir energy can only be extracted after a careful evaluation. We begin by applying the Abel–Plana formula to the summation over the discrete modes $l$, which are associated with the quantization along the direction perpendicular to the plates. This choice is particularly convenient because the Casimir effect arises precisely from the boundary-induced modification of the vacuum spectrum along this axis:
\begin{equation}
    \sum_{l=0}^{\infty}F(l) = \frac{F(0)}{2} + \int_{0}^{\infty} F(x) \, dx + i \int_{0}^{\infty} \frac{F(i x) - F(-i x)}{e^{2 \pi x} - 1} \, dx \ ,
\end{equation}
and defining the auxiliary parameter $N^{2}$ to compactify the remaining terms as:
\begin{equation}
    N^{2} = \left(1+\alpha_{\phi}^{2}\right)\left[\frac{2 \pi}{b}(q + \beta)\right]^{2} + m^{2} + 2 e B\left(n+\frac{1}{2}\right) \ ,
\end{equation}

we get

\begin{equation} \label{umasoma}
    \sum_{l=0}^{\infty}F(l) = \frac{N}{2} + \int_{0}^{\infty} \sqrt{\left(\frac{\pi x}{a}\right)^{2} + N^{2}} \, dx + i \int_{0}^{\infty} \frac{\sqrt{N^{2} + \left(\frac{i \pi x}{a}\right)^{2}} - \sqrt{N^{2} + \left(\frac{-i \pi x}{a}\right)^{2}}}{e^{2 \pi x} - 1} \, dx \ .
\end{equation}
Due to the branch cut of the square root on the imaginary axis for $x > aN/\pi$, the second integral in Eq. \eqref{umasoma}, which we denote as $\Lambda$, develops a discontinuity across the analytical continuation that yields a finite, real contribution given by:
\begin{equation}
    \Lambda = 2i \int_{\frac{aN}{\pi}}^{\infty} \frac{\sqrt{\left(\frac{\pi x}{a}\right)^{2}-N^{2}}}{e^{2 \pi x}-1} \, dx \ .
\end{equation}
Now, we can introduce the dimensionless variable $\nu = \pi x/a$, the integral is rewritten as:
\begin{equation}
    \Lambda = \frac{2i a}{\pi} \int_{N}^{\infty} \frac{\sqrt{\nu^{2}-N^{2}}}{e^{2 a \nu}-1} \, d\nu \ .
\end{equation}
By expanding the denominator in terms of a geometric series,
\begin{equation}
    \frac{1}{e^{2 a \nu}-1} = \sum_{j=1}^{\infty} e^{-2 a \nu j} \ ,
\end{equation}

Then

\begin{eqnarray}
    \Lambda =\frac{2 i a}{\pi} \sum_{j=1}^{\infty} \int_{N}^{\infty} \sqrt{\nu^{2}-N^{2}} e^{-2 a \nu j} d \nu \ .
\end{eqnarray}

The integral representation of the modified Bessel function of the second kind is given by

\begin{eqnarray}
    K_{\mu}(x)=\frac{\left(\frac{x}{2}\right)^{\mu} \Gamma(1 / 2)}{\Gamma\left(\mu+\frac{1}{2}\right)} \int_{1}^{\infty}\left(t^{2}-1\right)^{\mu-1 / 2} e^{-x t} d t \ ,
\end{eqnarray}

so,

\begin{eqnarray}
    \Lambda = i \sum_{j=1}^{\infty} \frac{N\cdot K_{1}\left(2 a N j\right)}{\pi j} \ .
\end{eqnarray}

Therefore, the first summation \eqref{umasoma} takes the following form:

\begin{eqnarray}
    \sum_{l=0}^{\infty} \omega_{n l q}=\frac{N}{2}+\int_{0}^{\infty} \sqrt{N^{2}+\left(\frac{\pi x}{a}\right)^{2}} d x- \sum_{j=1}^{\infty} \frac{N\cdot K_{1}\left(2 a N j\right)}{\pi j} \ .
\end{eqnarray}

Now, let us apply the second summation on $q$:

\begin{eqnarray}
\label{duassomas}
    \sum_{q=-\infty}^{\infty} \sum_{l=0}^{\infty} w_{n l q}=\frac{1}{2} \underbrace{\sum_{q=-\infty}^{\infty} N}_{(I)}+\int_{0}^{\infty}\underbrace{\sum_{q=-\infty}^{\infty} \sqrt{N^{2}+\left(\frac{\pi x}{a}\right)^{2}}}_{(II)} d x-\sum_{q=-\infty}^{\infty}  \sum_{j=1}^{\infty} \frac{N \cdot K_{1}(2 a N j)}{\pi j} \ .
\end{eqnarray}

Let us start with the second term, with the summation (II)

\begin{eqnarray}
    (II) = \sum_{q=-\infty}^{\infty} \sqrt{N^{2}+\left(\frac{\pi x}{a}\right)^{2}} = \sum_{q=-\infty}^{\infty} \sqrt{\left(1+\alpha_{\phi}^{2}\right) \left[\frac{2 \pi}{b}(\beta+q)\right]^{2} + m^{2}+2 e B(n+1 / 2)+\left(\frac{\pi x}{a}\right)^{2}} \ .
\end{eqnarray}

Defining $\tilde{b}^{2} = \frac{4 \pi ^{2}\left(1+\alpha_{\phi}^{2}\right)}{b^{2}}$, $\lambda ^{2} = m^{2}+2 e B(n+1 / 2)+\left(\frac{\pi x}{a}\right)^{2}$ and $\mu = \frac{\lambda }{\tilde{b}}$, we obtain

\begin{eqnarray}
    (II) = \tilde{b} \sum_{q=-\infty}^{\infty} \sqrt{(q+\beta)^{2}+\mu^{2}} \ .
\end{eqnarray}

But

\begin{eqnarray}
    \sum_{q=-\infty}^{\infty} f(q+\beta)=\sum_{q=0}^{\infty} f(q+\beta)+\sum_{q=0}^{-\infty} f(q+\beta)-f(\beta) \ ,
\end{eqnarray}

or better

\begin{eqnarray}
    \sum_{q=-\infty}^{\infty} f(q+\beta)=\sum_{q=0}^{\infty} f(q+\beta)+\sum_{q=0}^{\infty} f(-q+\beta)-f(\beta) \ .
\end{eqnarray}

So, our expression becomes

\begin{eqnarray}
    (II) = \tilde{b}\left\{\underbrace{\sum_{q=0}^{\infty} \sqrt{(q+\beta)^{2}+\mu^{2}}}_{(*)}+\underbrace{\sum_{q=0}^{\infty} \sqrt{(-q+\beta)^{2}+\mu^{2}}}_{(* *)}-\sqrt{\beta^{2}+\mu^{2}}\right\} \ .
\end{eqnarray}

Using the following Abel-Plana formula,

\begin{eqnarray}
    \sum_{q=0}^{\infty} f(q+a)=\int_{0}^{\infty} f\left(x'\right) d x'+\frac{f(a)}{2}+i \int_{0}^{\infty} \frac{f\left(a+i x'\right)-f\left(a-i x'\right)}{e^{2 \pi x'}-1} d x^{\prime} \ ,
\end{eqnarray}

we get

\begin{eqnarray}
    (*) = \int_{0}^{\infty} \sqrt{\left(x'^{2}+\mu^{2}\right)} d x'+\frac{\sqrt{\beta^{2}+\mu^{2}}}{2}+i \int_{0}^{\infty} \frac{\sqrt{(\beta+i x')^{2}+\mu^{2}}-\sqrt{\left(\beta-i x'\right)^{2}+\mu^{2}}}{e^{2 \pi x'}-1} d x' \ ,
\end{eqnarray}

and

\begin{eqnarray}
    (**) = \int_{0}^{\infty} \sqrt{\left(x'^{2}+\mu^{2}\right)} d x'+\frac{\sqrt{\beta^{2}+\mu^{2}}}{2}+i \int_{0}^{\infty} \frac{\sqrt{\left(-\beta+i x'\right)^{2}+\mu^{2}}-\sqrt{\left(-\beta-i x'\right)^{2}+\mu^{2}}}{e^{2 \pi x'}-1} dx' \ .
\end{eqnarray}

Therefore,

\begin{eqnarray}
    (II) = 2 \tilde{b}\left[\int_{0}^{\infty} \sqrt{x'^{2}+\mu^{2}} d x'-\underbrace{\int_{0}^{\infty} \frac{\sqrt{\left(x'+i \beta\right)^{2}-\mu^{2}}+\sqrt{\left(x'-i \beta\right)^{2}-\mu^{2}}}{e^{2 \pi x'}-1} d x'}_{(III)}\right] \ .
\end{eqnarray}

Using the geometric series and taking the following substitutions: $u=x'+i \beta$ and $\nu =x'-i \beta$, the integral (III) becomes:

\begin{eqnarray}
    (III)&=&\sum_{l'=1}^{\infty}\left\{\int_{0}^{\infty} e^{-2 \pi l'(u-i \beta)}\left[u^{2}-\mu^{2}\right]^{1 / 2} d u+\int_{0}^{\infty} e^{-2 \pi l'(\nu +i \beta)}\left[\nu ^{2}-\mu^{2}\right]^{1 / 2} d \nu \right\} \nonumber\\&=& \sum_{l'=1}^{\infty} 2 \cos{\left(2 \pi l' \beta\right)} \int_{\mu}^{\infty} e^{-2 \pi l' u}\left[u^{2}-\mu^{2}\right]^{1 / 2} d u = \frac{\mu}{\pi} \sum_{l'=1}^{\infty} \frac{\cos \left(2 \pi l' \beta\right) \cdot K_{1}\left(2 \pi \mu l'\right)}{l'} \ .
\end{eqnarray}

Thus,

\begin{eqnarray}
    (II)=2 \tilde{b}\left[\int_{0}^{\infty} \sqrt{\left(x'^{2}+\mu^{2}\right)} d x'-\frac{\mu}{\pi} \sum_{l'=1}^{\infty} \frac{\cos \left(2 \pi l' \beta\right) \cdot K_{1}\left(2 \pi \mu l'\right)}{l'}\right] \ .
\end{eqnarray}

Now, going back to \eqref{duassomas}, let us apply the integral in (II)

\begin{eqnarray}
\label{integralin(II)}
    \int_{0}^{\infty}(II)dx&=&2 \tilde{b}\int_{0}^{\infty}\int_{0}^{\infty} \sqrt{\left(x'^{2}+\mu^{2}\right)} d x' dx-\frac{2}{\pi} \sum_{l'=1}^{\infty} \frac{\cos \left(2 \pi l' \beta\right)}{l'}\nonumber\\&\times&\underbrace{\int_{0}^{\infty}\sqrt{m^{2}+2eB\left(n+1/2\right)+\left(\frac{\pi x}{a}\right)^{2}} \cdot K_{1}\left(\frac{2 \pi l'\sqrt{m^{2}+2eB\left(n+1/2\right)+\left(\frac{\pi x}{a}\right)^{2}}}{\tilde{b}}\right)dx}_{(IV)} \ .
\end{eqnarray}

To solve the integral (IV), we will make the following changes of variables: $\lambda '^{2}=m^{2}+2 e B \left(n+1/2 \right)$, $\alpha = \frac{\pi }{a}$ and $\alpha x= \lambda' \sinh{(t)}$:

\begin{eqnarray}
    (IV)=\frac{\lambda '^{2}}{2 \alpha}\left[\int_{0}^{\infty} \cosh (2 t) \cdot K_{1}(\xi \cosh (t)) d t+\int_{0}^{\infty} K_{1}(\xi \cosh (t)) d t\right] , \  \text{where} \ \xi=\frac{2 \pi l' \lambda '}{\tilde{b}} \ .
\end{eqnarray}

Using the integral identity (6.664-6) given in Ref. \cite{Grad_14}:

\begin{eqnarray}
    \int_{0}^{\infty} \cosh (2 \mu x) K_{2 \nu }\left(2 a \cosh (x)\right) d x=\frac{1}{2} K_{\mu +\nu }(a) \cdot K_{\mu -\nu }(a) \ ,
\end{eqnarray}

we obtain

\begin{eqnarray}
    (IV)=\frac{\lambda '^{2}}{2 \alpha}\left[\frac{1}{2} K_{3 / 2}(\xi / 2) \cdot K_{-1 / 2}(\xi / 2)+\frac{1}{2} K_{1 / 2}(\xi / 2) \cdot K_{-1 / 2}(\xi / 2)\right] \ .
\end{eqnarray}

Recall that $K_{\nu }(z)=K_{-\nu }(z)$, $K_{1 / 2}(z)=\sqrt{\frac{\pi}{2 z}} e^{-z}$ and $K_{3 / 2}(z)=\sqrt{\frac{\pi}{2 z}} e^{-z}\left(1+\frac{1}{z}\right)$, then the expression becomes:

\begin{eqnarray}
    (IV) = \frac{a \tilde{b}\lambda '}{4 \pi l'} e^{-\frac{2 \pi l' \lambda '}{\tilde{b}}}\left(1+\frac{\tilde{b}}{2 \pi l' \lambda '}\right) \ .
\end{eqnarray}

Therefore, equation \eqref{integralin(II)} becomes

\begin{eqnarray}
    \int_{0}^{\infty}(II) d x=2 \tilde{b} \int_{0}^{\infty} \int_{0}^{\infty} \sqrt{\left(x'^{2}+\mu^{2}\right)} d x' d x-\frac{a \tilde{b}\lambda '}{2 \pi^{2}} \sum_{l'=1}^{\infty} \frac{\cos \left(2 \pi l' \beta\right)}{l'^{2}}  e^{-\frac{2 \pi l' \lambda '}{\tilde{b}}} \left(1+\frac{\tilde{b}}{2 \pi l' \lambda '}\right) \ .
\end{eqnarray}

Now, to solve the summation (I) of equation \eqref{duassomas}, we use the same procedure performed for the summation (II) and find:

\begin{eqnarray}
    (I)=2 \tilde{b}\left[\int_{0}^{\infty} \sqrt{x'^{2}+\mu'^{2}} d x'-\frac{\mu'}{\pi} \sum_{l'=1}^{\infty} \frac{\cos{\left(2 \pi l' \beta \right)} \cdot K_{1}\left(2 \pi \mu' l'\right)}{l'}\right] ,\ \text{where} \ \mu ' = \frac{\lambda '}{\tilde{b}}  \ .
\end{eqnarray}

Therefore, the equation with the two summations \eqref{duassomas} is

\begin{eqnarray}
    \sum_{q=-\infty}^{\infty} \sum_{l=0}^{\infty} \omega_{n l q} &=& \tilde{b}\int_{0}^{\infty} \sqrt{x'^{2}+\mu'^{2}} d x'-\frac{\lambda'}{\pi} \sum_{l'=1}^{\infty} \frac{\cos{\left(2 \pi l' \beta \right)} \cdot K_{1}\left(2 \pi \mu' l'\right)}{l'} + 2 \tilde{b} \int_{0}^{\infty} \int_{0}^{\infty} \sqrt{x'^{2}+\mu^{2}} d x' d x \nonumber\\&-& \frac{a \tilde{b}\lambda '}{2 \pi^{2}} \sum_{l'=1}^{\infty} \frac{\cos \left(2 \pi l' \beta\right)}{l'^{2}}  e^{-\frac{2 \pi l' \lambda '}{\tilde{b}}} \left(1+\frac{\tilde{b}}{2 \pi l' \lambda '}\right) - \sum_{q=-\infty}^{\infty} \sum_{j=1}^{\infty} \frac{N \cdot K_{1}(2 a N j)}{\pi j} \ .
\end{eqnarray}

Now, let us finally apply the third summation on $n$:

\begin{eqnarray}
\label{três somas}
    \sum_{n=0}^{\infty} \sum_{q=-\infty}^{\infty} \sum_{l=0}^{\infty} \omega_{n l q} &=& \tilde{b}\int_{0}^{\infty} \sum_{n=0}^{\infty} \sqrt{x'^{2}+\mu'^{2}} d x'-\frac{\lambda'}{\pi} \sum_{n=0}^{\infty} \sum_{l'=1}^{\infty} \frac{\cos{\left(2 \pi l' \beta \right)} \cdot K_{1}\left(2 \pi \mu' l'\right)}{l'} \nonumber\\&+&2 \tilde{b}\int_{0}^{\infty} \int_{0}^{\infty} \sum_{n=0}^{\infty} \sqrt{x'^{2}+\mu ^{2}} d x' dx - \frac{a \tilde{b}\lambda '}{2 \pi^{2}} \sum_{n=0}^{\infty} \sum_{l'=1}^{\infty} \frac{\cos \left(2 \pi l' \beta\right)}{l'^{2}}  e^{-\frac{2 \pi l' \lambda '}{\tilde{b}}} \left(1+\frac{\tilde{b}}{2 \pi l' \lambda '}\right) \nonumber\\&-& \sum_{n=0}^{\infty} \sum_{q=-\infty}^{\infty} \sum_{j=1}^{\infty} \frac{N \cdot K_{1}(2 a N j)}{\pi j} \ .
\end{eqnarray}

The integrals over $x'$ and the double integral over $x$ and $x'$ correspond to the continuum contributions. The first is a surface term from the $l=0$ mode, independent of $a$, and the second is the five-dimensional bulk vacuum energy, both in the presence of the magnetic field. These terms are divergent and do not depend on the quasiperiodicity. Within the Casimir renormalization prescription, they are removed by subtracting the corresponding reference vacuum, with the same field $B$ but without the mode discretization induced by the compactification (and, in the case of the bulk term, without the plates). The remaining finite terms contain the dependence on the quasiperiodicity, the magnetic field, and the compact geometry, and are retained in the renormalized vacuum energy, given by

\begin{eqnarray}
\label{renormalized vacuum energy}
    E_{\mathrm{vac}}^{\mathrm{ren}} &=& -\frac{L^{2} e B}{2 \pi^{2}}\sum_{n=0}^{\infty}\Bigg\{ \sum_{l'=1}^{\infty} \frac{\lambda' \cos{\left(2 \pi l' \beta\right)}}{l'} \left[ K_{1}\left(\frac{2 \pi \lambda' l'}{\tilde{b}}\right) + \frac{a\tilde{b}}{2\pi l'} e^{-\frac{2\pi l'\lambda'}{\tilde{b}}} \left(1 + \frac{\tilde{b}}{2\pi l' \lambda'} \right) \right] \nonumber\\&+& \sum_{q=-\infty}^{\infty} \sum_{j=1}^{\infty} \frac{N \cdot K_{1}\left(2 a  N j \right)}{j}\Bigg\} \ ,
\end{eqnarray}

where $\lambda'^{2}=m^{2}+2eB\left(n+\frac{1}{2}\right)$, $\tilde{b}=\frac{2\pi\sqrt{1+\alpha_{\phi}^{2}}}{b}$ and $N=\sqrt{\lambda'^{2}+\tilde{b}^{2}\left(q+\beta\right)^2}$.

\subsection{Casimir interaction energy}

Note that the renormalized vacuum energy in \eqref{renormalized vacuum energy} can be decomposed into three contributions:

\begin{eqnarray}
    E_{\mathrm{vac}}^{\mathrm{ren}}(a)=E_{\mathrm{surface}}+E_{\mathrm{bulk}}(a)+E_{\mathrm{int}}(a) \ .
\end{eqnarray}

The surface term:

\begin{eqnarray}
    E_{\mathrm{surface}} = -\frac{L^{2}eB}{2\pi^{2}}\sum_{n=0}^{\infty}\sum_{l'=1}^{\infty}\frac{\lambda'\cos(2\pi l'\beta)}{l'}K_{1}\left(\frac{2\pi\lambda'l'}{\tilde{b}}\right) \ ,
    \label{Surface}
\end{eqnarray}

is independent of \(a\) and therefore will not contribute to the Casimir force. 

The bulk term:

\begin{eqnarray}
    E_{\mathrm{bulk}}(a) = -\frac{L^{2}a\tilde{b}eB}{4\pi^{3}}\sum_{n=0}^{\infty}\sum_{l'=1}^{\infty}\frac{\lambda'\cos(2\pi l'\beta)}{l'^{2}}e^{-\frac{2\pi l'\lambda'}{\tilde{b}}}\left(1+\frac{\tilde{b}}{2\pi l'\lambda'}\right) \ ,
    \label{Bulk}
\end{eqnarray}

is proportional to the plate separation \(a\), giving rise to a separation-independent vacuum pressure. 

Finally, the Casimir interaction energy:

\begin{eqnarray}
    E_{\mathrm{int}}(a) = -\frac{L^{2}eB}{2\pi^{2}}\sum_{n=0}^{\infty}\sum_{q=-\infty}^{\infty}\sum_{j=1}^{\infty}\frac{N K_{1}\left(2aNj\right)}{j} \ ,
    \label{interaction energy}
\end{eqnarray}

contains the genuine plate-dependent contribution to the Casimir force.

To investigate the influence of the model parameters on the Casimir interaction energy, we numerically evaluate equation \eqref{interaction energy} and plot the dimensionless quantity $a^3E_{\mathrm{int}}/L^2$ as a function of $ma$, considering different values of the quasiperiodicity parameter $\beta$, the Lorentz-violating parameter $\alpha_{\phi}$, the geometric ratio $a/b$, and the magnetic field $eBa^2$.

\begin{figure}[htbp]
    \centering
    \includegraphics[width=\textwidth]{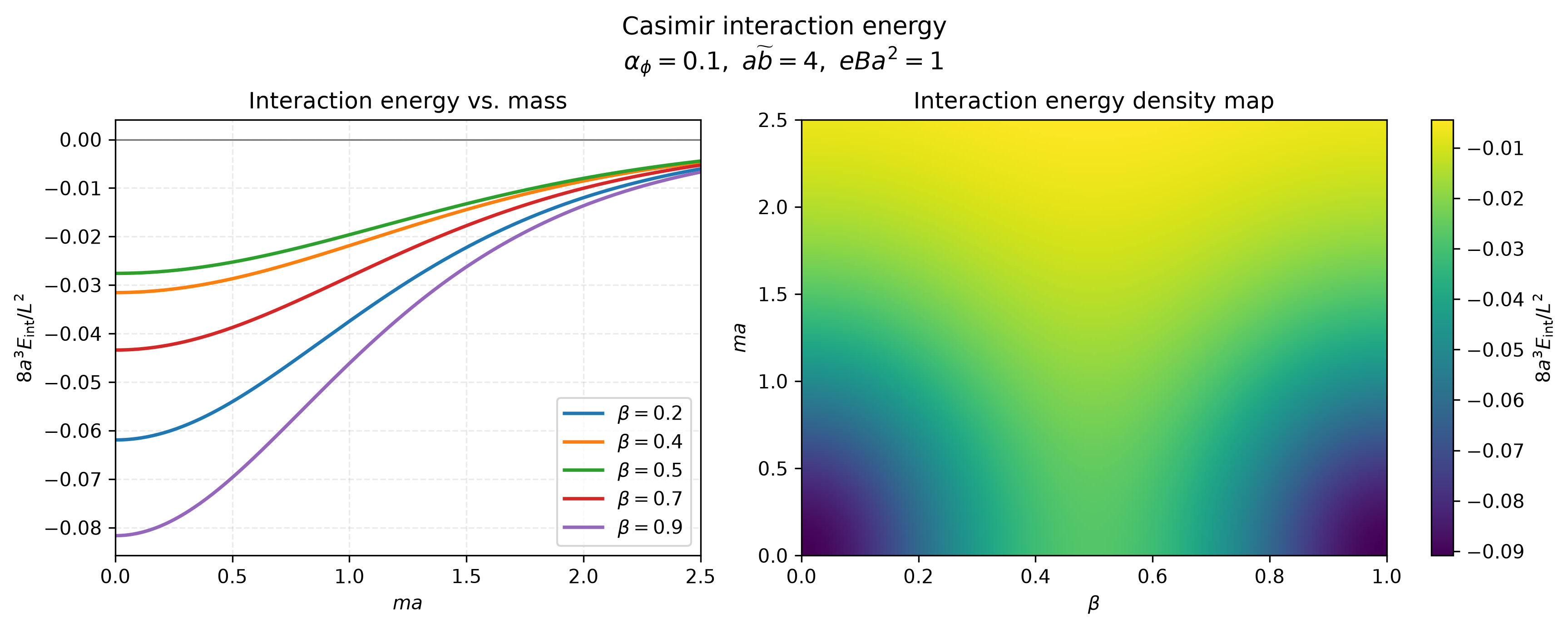}
    \caption{Dimensionless Casimir interaction energy as a
    function of the mass parameter $ma$ for different values
    of the quasiperiodicity parameter $\beta$, with
    $\alpha_\phi=0.1$, $a\widetilde{b}=4$ and $eBa^2=1$.
    The density plot exhibits the symmetry of the energy
    around $\beta=0.5$. The interaction energy remains
    negative for all values of $\beta$ and approaches zero
    as the field mass increases.}
    \label{fig:energy_beta}
\end{figure}

\begin{figure}[htbp]
    \centering
    \includegraphics[width=\textwidth]{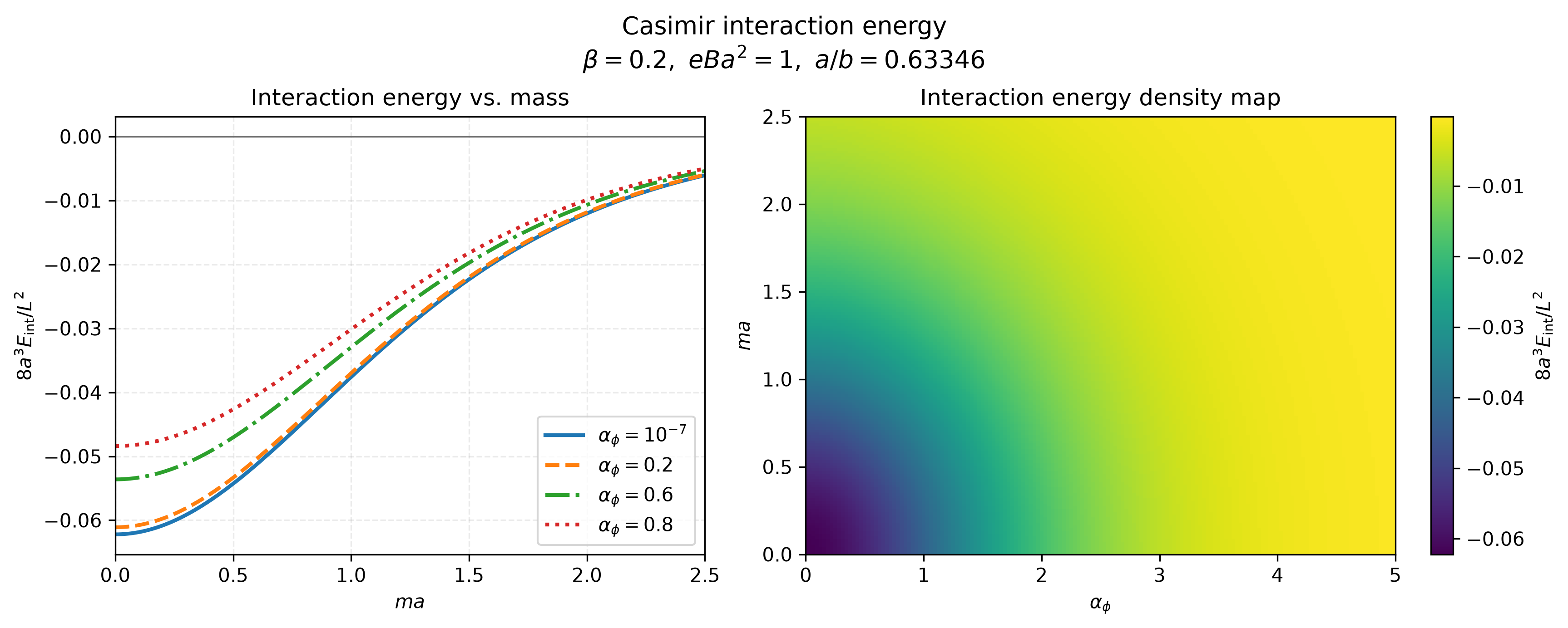}
    \caption{Dimensionless Casimir interaction energy as a
    function of the mass parameter $ma$ for different values
    of the Lorentz-violating parameter $\alpha_\phi$, with
    $\beta=0.2$, $a/b\simeq0.63346$ and $eBa^2=1$.
    Increasing $\alpha_\phi$ suppresses the magnitude of
    the interaction energy, shifting the curves toward zero.
    The density plot illustrates the combined dependence
    of the interaction energy on $ma$ and $\alpha_\phi$.}
    \label{fig:energy_alpha}
\end{figure}

Figures \ref{fig:energy_beta} and \ref{fig:energy_alpha} show that the interaction energy remains negative and approaches zero as the field mass increases. The dependence on $\beta$ exhibits a symmetry around $\beta=0.5$, where the magnitude of the energy is minimized. Furthermore, increasing $\alpha_{\phi}$ reduces the magnitude of the interaction energy, since the aether coupling increases the effective masses of the Kaluza-Klein modes, suppressing their contributions.

\begin{figure}[htbp]
    \centering
    \includegraphics[width=\textwidth]{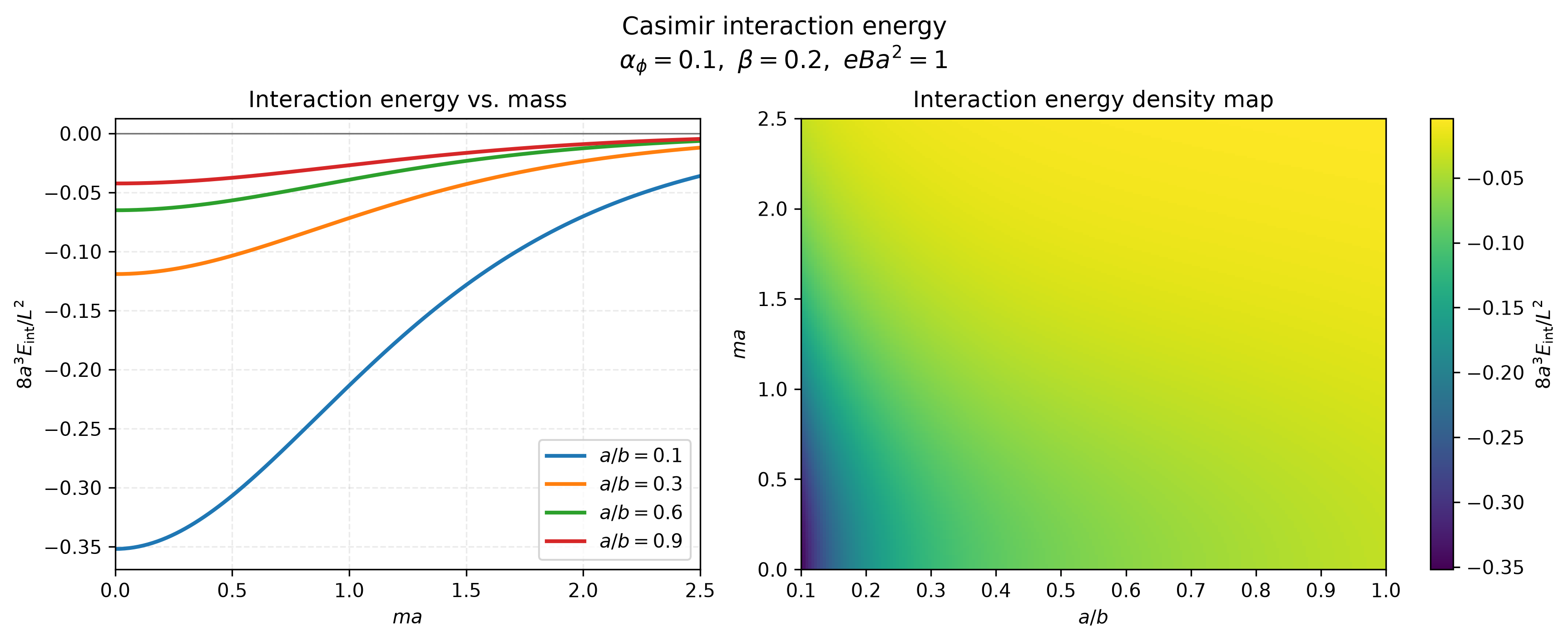}
    \caption{Dimensionless Casimir interaction energy as a
    function of the mass parameter $ma$ for different values
    of the geometric ratio $a/b$, with $\alpha_\phi=0.1$,
    $\beta=0.2$ and $eBa^2=1$.
    Smaller values of $a/b$, corresponding to larger
    compactification lengths at fixed plate separation,
    enhance the magnitude of the interaction energy.
    The density plot illustrates the dependence of the
    energy on both the mass parameter and the geometric
    ratio.}
    \label{fig:energy_ratio}
\end{figure}

\begin{figure}[htbp]
    \centering
    \includegraphics[width=\textwidth]{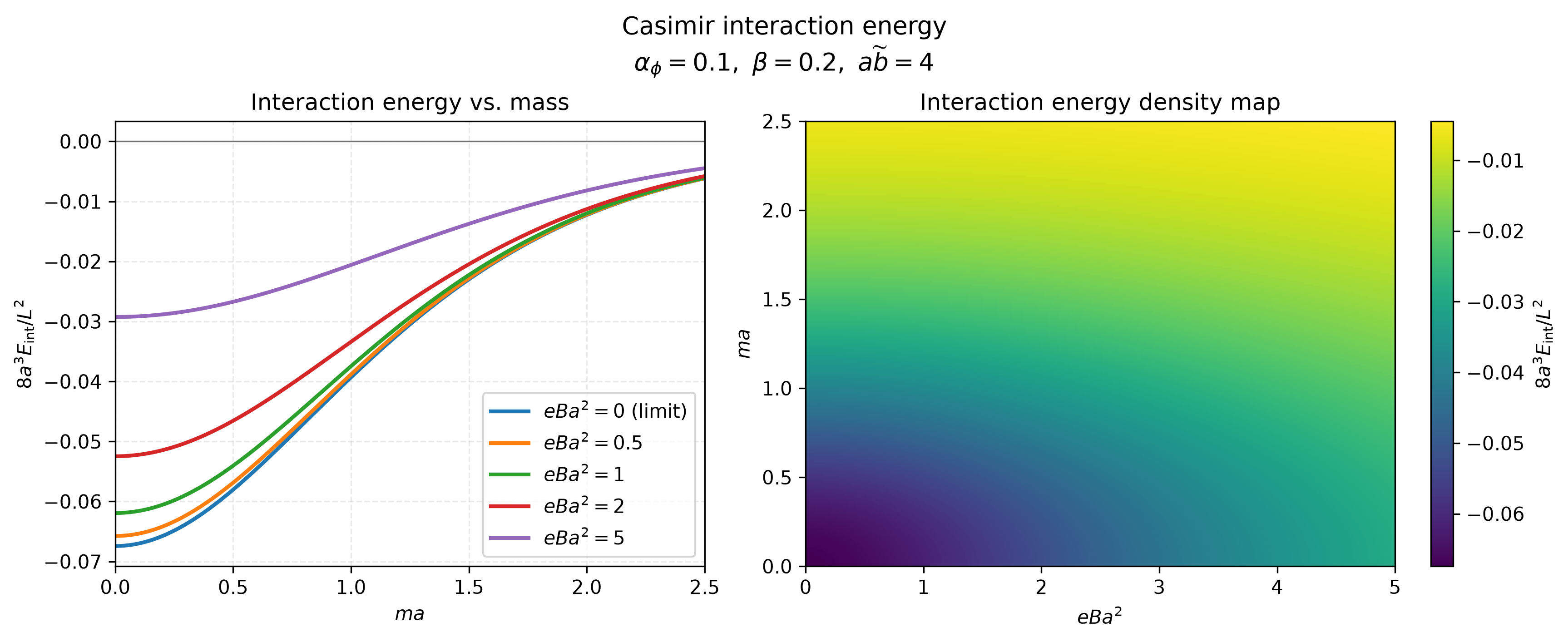}
    \caption{Dimensionless Casimir interaction energy as a
    function of the mass parameter $ma$ for different values
    of the dimensionless magnetic field parameter $eBa^2$,
    with $\alpha_\phi=0.1$, $\beta=0.2$ and
    $a\widetilde{b}=4$.
    Increasing the magnetic field suppresses the magnitude
    of the interaction energy, particularly in the
    small-mass regime. The zero-field curve is obtained
    by taking the limit $B\to0$.
    The density plot illustrates the combined influence
    of the field mass and the magnetic field strength.}
    \label{fig:energy_magnetic}
\end{figure}

Figures \ref{fig:energy_ratio} and \ref{fig:energy_magnetic} illustrate the effects of the compactification length and the external magnetic field. Decreasing $a/b$ enhances the magnitude of the negative interaction energy, as more Kaluza-Klein modes contribute significantly. Conversely, increasing the magnetic field suppresses the interaction energy due to the larger effective masses associated with the Landau levels. This suppression is particularly pronounced in the small-mass regime.

\clearpage

If the magnetic field and the compactified vacuum have the same properties inside and outside the plates, the corresponding bulk pressures cancel. Consequently, the net Casimir force acting between the plates is determined solely by the interaction energy, given by

\begin{eqnarray}
    F_C=-\frac{\partial E_{\mathrm{int}}}{\partial a}= -\frac{L^{2}eB}{2\pi^{2}}\sum_{n=0}^{\infty}\sum_{q=-\infty}^{\infty}\sum_{j=1}^{\infty}N^{2}\Bigg[K_{0}(2ajN)+K_{2}(2ajN)\Bigg] \ .
    \label{Casimir force}
\end{eqnarray}

We now investigate the behavior of the Casimir force by numerically evaluating equation \eqref{Casimir force}. The dimensionless force $a^4F_C/L^2$ is plotted as a function of $ma$ for the same physical parameters considered in the interaction energy analysis, allowing us to examine how the magnetic field, compactification, and Lorentz violation affect the attractive force between the plates.

\begin{figure}[htbp]
    \centering
    \includegraphics[width=\textwidth]{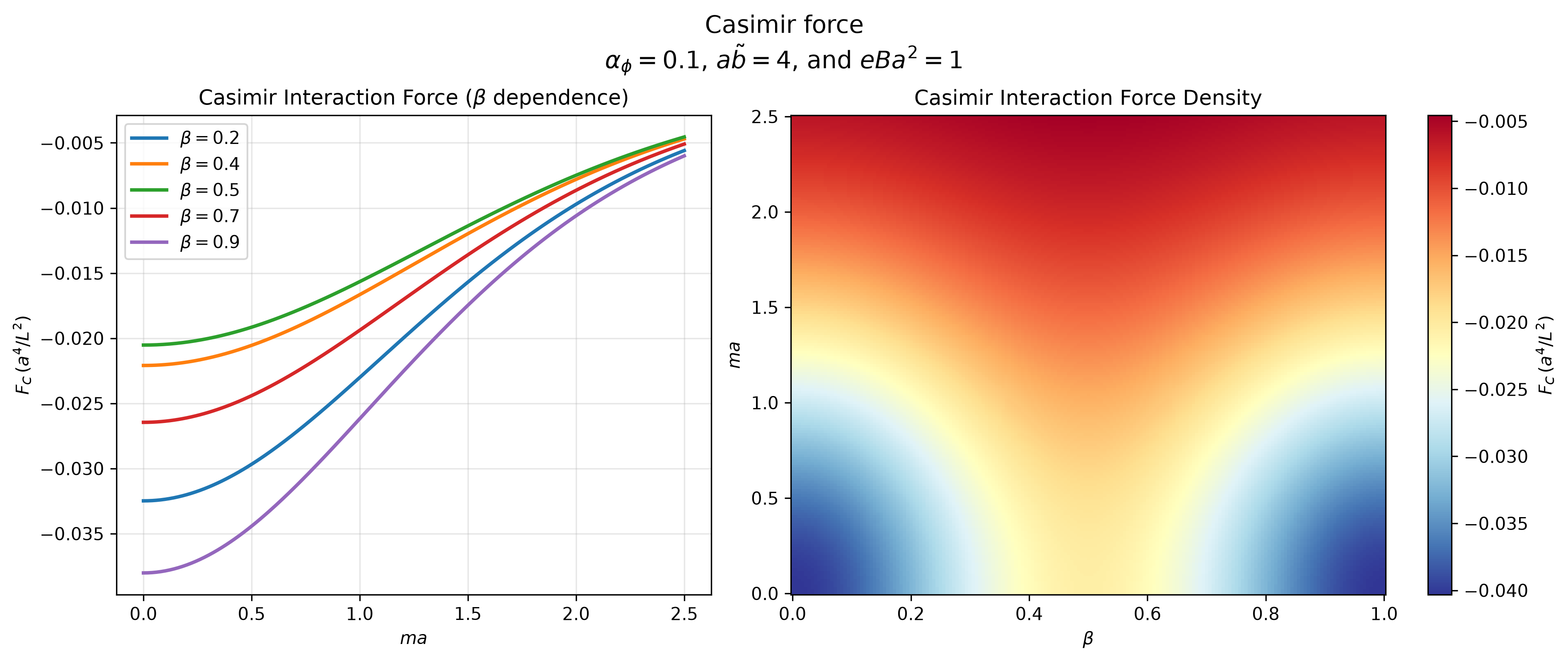}
    \caption{Dimensionless Casimir interaction force as a
    function of the mass parameter $ma$ for different values
    of the quasiperiodicity parameter $\beta$, with
    $\alpha_\phi=0.1$, $a\widetilde{b}=4$ and $eBa^2=1$.
    The density plot exhibits the symmetry of the force
    around $\beta=0.5$. The interaction force remains
    attractive for all values of $\beta$ and approaches
    zero as the field mass increases.}
    \label{fig:force_beta}
\end{figure}

\begin{figure}[htbp]
    \centering
    \includegraphics[width=\textwidth]{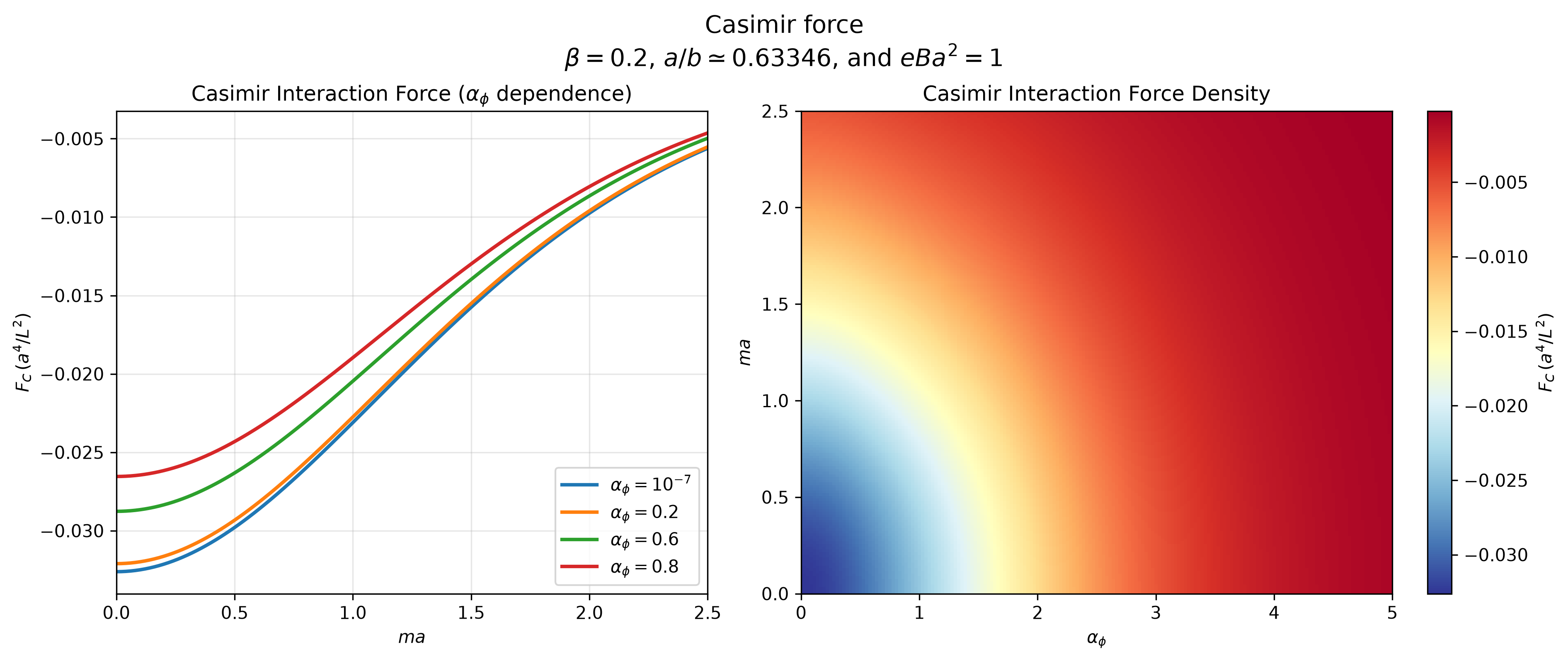}
    \caption{Dimensionless Casimir interaction force as a
    function of the mass parameter $ma$ for different values
    of the Lorentz-violating parameter $\alpha_\phi$, with
    $\beta=0.2$, $a/b\simeq0.63346$ and $eBa^2=1$.
    Increasing $\alpha_\phi$ suppresses the magnitude of
    the attractive force, shifting the curves toward zero.
    The density plot illustrates the combined dependence
    of the interaction force on $ma$ and $\alpha_\phi$.}
    \label{fig:force_alpha}
\end{figure}

Figures \ref{fig:force_beta} and \ref{fig:force_alpha} show that the Casimir interaction force remains attractive for all considered parameters, with its magnitude decreasing as the field mass increases. The quasiperiodicity parameter exhibits a symmetric behavior around $\beta=0.5$, where the attractive force is weakest. Similarly, increasing $\alpha_{\phi}$ suppresses the contribution of the excited Kaluza-Klein modes, reducing the magnitude of the force.

\begin{figure}[htbp]
    \centering
    \includegraphics[width=\textwidth]{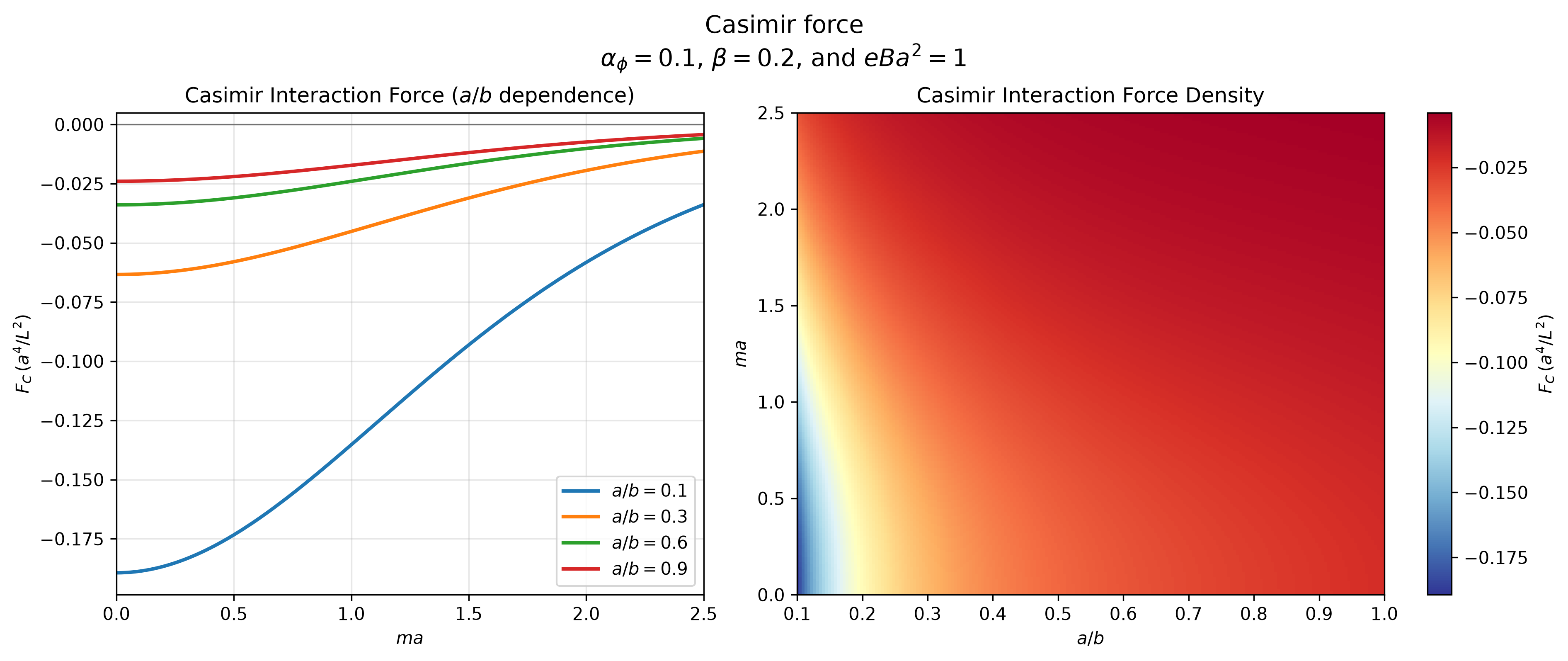}
    \caption{Dimensionless Casimir interaction force as a
    function of the mass parameter $ma$ for different values
    of the geometric ratio $a/b$, with $\alpha_\phi=0.1$,
    $\beta=0.2$ and $eBa^2=1$.
    Smaller values of $a/b$, corresponding to larger
    compactification lengths at fixed plate separation,
    enhance the magnitude of the attractive force.
    The density plot illustrates the dependence of the
    interaction force on both the mass parameter and
    the geometric ratio.}
    \label{fig:force_ratio}
\end{figure}

\begin{figure}[htbp]
    \centering
    \includegraphics[width=\textwidth]{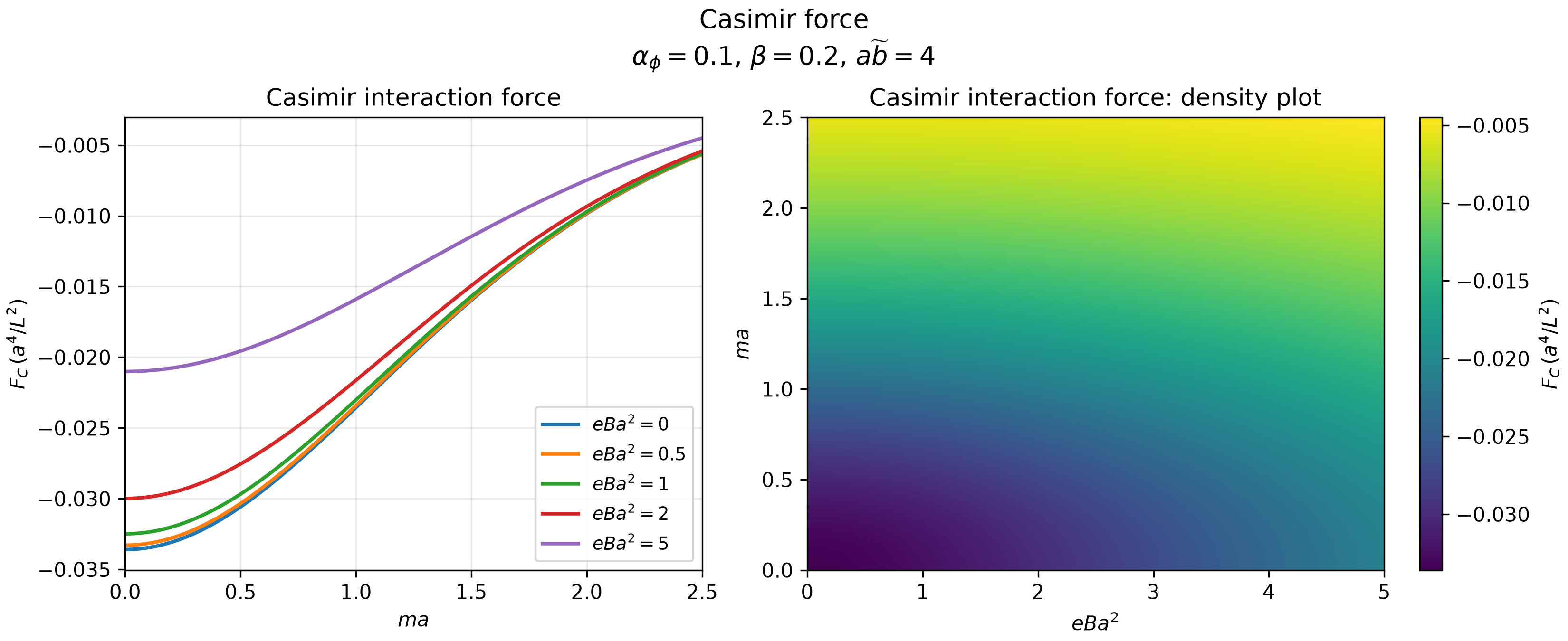}
    \caption{Dimensionless Casimir interaction force as a
    function of the mass parameter $ma$ for different values
    of the dimensionless magnetic field parameter $eBa^2$,
    with $\alpha_\phi=0.1$, $\beta=0.2$ and
    $a\widetilde{b}=4$.
    Increasing the magnetic field suppresses the magnitude
    of the attractive force, particularly in the small-mass
    regime. The zero-field curve is obtained by taking
    the limit $B\to0$, corresponding to the magnetic-field-
    independent contribution in Eq.~(65).
    The density plot illustrates the combined influence
    of the field mass and the magnetic field strength.}
    \label{fig:force_magnetic}
\end{figure}

Figures \ref{fig:force_ratio} and \ref{fig:force_magnetic} show that decreasing the ratio $a/b$ enhances the attractive force, whereas increasing the magnetic field reduces its magnitude. These results indicate that the compact extra dimension strengthens the Casimir interaction through the additional Kaluza-Klein modes, while the magnetic field and the aether coupling suppress their contributions. Overall, the interaction force remains negative and becomes progressively weaker as the field mass increases.

\clearpage

\section{Limiting Cases}
\label{limits}

\subsection{Weak Magnetic Field Limit}

In the weak magnetic field limit $\left(eB \ll m^2\right)$, the summation over the Landau levels in \eqref{renormalized vacuum energy} can be expanded. Retaining terms up to second order in the magnetic field and defining $\Omega_q=\sqrt{m^2+\tilde{b}^2(q+\beta)^2}$, we obtain the magnetic correction to the renormalized vacuum energy:
    
\begin{eqnarray}
E_{\mathrm{vac}}^{\mathrm{ren}} &\simeq& -\frac{L^2}{2\pi^2}\Bigg\{\frac{m^2\tilde{b}}{2\pi}\sum_{l'=1}^{\infty}\frac{\cos(2\pi l'\beta)}{l'^2}K_2\left(\frac{2\pi l'm}{\tilde{b}}\right)+\frac{am^{5/2}\tilde{b}^{3/2}}{2\pi^2}\sum_{l'=1}^{\infty}\frac{\cos(2\pi l'\beta)}{l'^{5/2}}K_{5/2}\left(\frac{2\pi l'm}{\tilde{b}}\right)\nonumber\\
&+&\frac{1}{2a}\sum_{q=-\infty}^{\infty}\sum_{j=1}^{\infty}\frac{\Omega_q^2}{j^2}K_2(2aj\Omega_q)-\frac{(eB)^2}{12}\Bigg[\frac{\pi}{\tilde{b}}\sum_{l'=1}^{\infty}\cos(2\pi l'\beta)K_0\left(\frac{2\pi l'm}{\tilde{b}}\right)\nonumber\\
&+&\frac{a}{2}\sum_{l'=1}^{\infty}\frac{\cos(2\pi l'\beta)}{l'}e^{-\frac{2\pi l'm}{\tilde{b}}}+a\sum_{q=-\infty}^{\infty}\sum_{j=1}^{\infty}K_0(2aj\Omega_q)\Bigg]\Bigg\}+O\left((eB)^4\right) \  .
\label{Energia de Casimir para campo magnético fraco}
\end{eqnarray}

Note that the first three terms of our expansion do not depend on the magnetic field, as they represent the renormalized vacuum energy in the absence of a magnetic field, which is exactly the result found in \cite{Farias_26}. The last three terms represent the magnetic corrections to the renormalized vacuum energy.

The Casimir force in the weak magnetic field regime can be obtained by differentiating the interaction contribution in \eqref{Energia de Casimir para campo magnético fraco} with respect to the plate separation $a$. Since the bulk pressure cancels when the vacuum properties are identical inside and outside the plates, we obtain

\begin{eqnarray}
\label{eq:ForceWeak}
F_C &\simeq& -\frac{L^2}{4\pi^2a^2}\sum_{q=-\infty}^{\infty}\sum_{j=1}^{\infty}\frac{\Omega_q^2}{j^2}\Bigg[3K_2(2aj\Omega_q)+2aj\Omega_q K_1(2aj\Omega_q)\Bigg]\nonumber\\
&-&\frac{L^2(eB)^2}{24\pi^2}\sum_{q=-\infty}^{\infty}\sum_{j=1}^{\infty}\Bigg[K_0(2aj\Omega_q)-2aj\Omega_q K_1(2aj\Omega_q)\Bigg]+O\left((eB)^4\right) \ .
\end{eqnarray}

The first term corresponds to the Casimir interaction force in the absence of a magnetic field, whereas the second term represents the magnetic correction, which is quadratic in $B$.

For periodic boundary conditions ($\beta=0$), we consider the regime $ma\ll1$, and $a\tilde{b}\gg1$. Retaining the leading contributions from the zero mode, together with the first exponentially suppressed corrections from the excited Kaluza-Klein modes, the equation \eqref{eq:ForceWeak} yields

\begin{eqnarray}
    F_C &\simeq& -\frac{\pi^2L^2}{240a^4}+\frac{L^2m^2}{48a^2}-\frac{L^2(eB)^2}{48\pi^2}\Bigg[\gamma_E+1+\ln\left(\frac{ma}{2\pi}\right)\Bigg]-\frac{L^2\tilde{b}^{5/2}}{2\pi^{3/2}a^{3/2}}e^{-2a\tilde{b}}+ \dots \  .
    \label{Corrections}
\end{eqnarray}

Here, $\gamma_E\approx0.5772$ is the Euler-Mascheroni constant. The first term reproduces the standard four-dimensional Casimir force, while the remaining terms describe the leading corrections associated with the field mass, magnetic field, and compact extra dimension with the aether coupling parameter. This expression collects the leading contributions from different physical sectors rather than representing a complete asymptotic expansion ordered by a single small parameter.

\subsection{Strong Magnetic Field Limit}

In the strong magnetic field regime $\left(eB\gg m^2,a^{-2},\tilde{b}^2\right)$, the dominant contribution to the interaction energy in \eqref{interaction energy} arises from the lowest Landau level, $n=0$, and $j=1$. Using the asymptotic behavior of the Bessel function, the interaction energy is on the order of

\begin{equation}
E_{\mathrm{int}}\sim-\frac{L^2eB\sqrt{m^2+eB}}{4\pi a\tilde{b}}e^{-2a\sqrt{m^2+eB}} \ .
\label{Strong magnetic}
\end{equation}

As expected, this result shows that the interaction energy and consequently the Casimir force (in the bosonic case) is exponentially suppressed in the strong magnetic field limit, as obtained from the literature \cite{Cougo_99,Ostrowski_06,Erdas_13,Erdas_14,Erdas_16,Erdas_24,Erdas_25.2,Erdas_20}.

\section{Conclusion}
\label{conclusion}

In this work, we investigated the Casimir effect for a charged massive complex scalar field confined between two parallel plates in the presence of a uniform external magnetic field and a Lorentz-violating aether background along a compact extra dimension. Imposing Neumann boundary conditions on the plates and quasiperiodic conditions along the fifth dimension, we employed canonical quantization and the Abel-Plana summation formula to obtain an analytical expression for the renormalized vacuum energy in Eq. \eqref{renormalized vacuum energy}. This energy was decomposed into surface contribution in Eq. \eqref{Surface}, bulk contribution in Eq. \eqref{Bulk}, and interaction contribution in Eq. \eqref{interaction energy}, allowing us to identify the interaction term responsible for the net Casimir force between the plates in Eq. \eqref{Casimir force}.

Our numerical results show that the Casimir interaction energy remains negative and the corresponding force is always attractive within the considered configuration. Both quantities exhibit a symmetric dependence on the quasiperiodicity parameter $\beta$ around $\beta=0.5$, where their magnitudes are minimized. Furthermore, increasing the field mass, magnetic field strength, or Lorentz-violating parameter $\alpha_{\phi}$ suppresses the magnitude of the Casimir interaction. In contrast, increasing the compactification length enhances the contribution of the Kaluza--Klein modes, leading to a stronger attractive interaction.

We also investigated the weak and strong magnetic field limits. In the weak field regime, we obtained in Eq. \eqref{eq:ForceWeak} the leading magnetic correction to the Casimir force, which is quadratic in $B$. For periodic boundary conditions and sufficiently large $a\tilde{b}$, the standard four-dimensional Casimir force is recovered in Eq. \eqref{Corrections}, together with corrections arising from the field mass, magnetic background, and compact extra dimension. In the strong-field regime, the interaction energy in Eq. \eqref{Strong magnetic} becomes exponentially suppressed, indicating that sufficiently intense magnetic fields substantially weaken the Casimir interaction.

These results demonstrate how the combined effects of magnetic fields, quasiperiodic boundary conditions, and Lorentz violation induced by the aether modify the quantum vacuum interaction in higher-dimensional field theories. In particular, the Lorentz-violating parameter modifies the effective Kaluza-Klein spectrum, providing an additional mechanism for controlling the magnitude of the Casimir force. Our findings extend previous investigations of massive scalar fields in compact extra dimensions by incorporating an external magnetic background and may provide a basis for further studies involving finite temperature effects and more general geometrical configurations.

{\acknowledgments}

The authors would like to thank CNPq and CAPES for partial financial support. R.A.D. and K.E.L.F. are grateful to CNPq for financial support. S.W.R.S. thanks CAPES for the financial support. M. B. Cruz acknowledges financial support from the Conselho Nacional de Desenvolvimento Cient\'{i}fico e Tecnol\'{o}gico (CNPq), through grant 301812/2026-8. E.P. acknowledges support from CNPq (Grant 304852/2017-1, and Universal 406875/2023-5). F. A. Brito acknowledges CNPq (Grant no. 309092/2022-1) and Paraíba State Research Support Foundation (Universal FAPESQ) for financial support. K.E.L.F. also thanks the Para\'iba State Research Support Foundation (FAPESQ) for CIQUANTA project and also the ENSEMBLE3 project, which is carried out within the 2.1 International Research Agendas programme of the Foundation for Polish Science co-financed by the European Union under the European Funds for Smart Economy 2021-2027 (FENG.02.01-IP.05-0044/24), project (MAB/2020/14), which is carried out within the International Research Agendas Programme (IRAP) of the Foundation for Polish Science co-financed by the European Union under the European Regional Development Fund and the Teaming Horizon 2020 programme (GA. No. 857543) of the European Commission and the project of the Minister of Science and Higher Education "Support for the activities of Centers of Excellence established in Poland under the Horizon 2020 program" under contract No. MEiN/2023/DIR/3797.


\end{document}